\documentclass[a4paper, 10pt, twocolumn]{article} 
\usepackage[british]{babel}
\usepackage{microtype}
\usepackage{amsmath,amsfonts,amsthm}
\usepackage[svgnames,table]{xcolor}
\definecolor{GammaDarkGreen}{rgb}{0.113,0.278,0.2745}
\definecolor{GammaCharcoal}{rgb}{0.0706, 0.0706, 0.0706}
\definecolor{GammaRed}{HTML}{B71325}
\definecolor{GammaGreen}{HTML}{004846}
\usepackage{booktabs}
\usepackage{lastpage}
\usepackage{graphicx}
\usepackage{enumitem}
\setlist{leftmargin=*,itemsep=0.4ex,parsep=0ex,topsep=0.8ex,partopsep=0ex}
\setlist[itemize]{label=\color{GammaRed}$\triangleright$}
\usepackage{sectsty}
\chapterfont{\normalfont\Large\color{GammaRed}}
\sectionfont{\normalfont\Large\color{GammaRed}}
\subsectionfont{\normalfont\large\color{GammaCharcoal}}
\subsubsectionfont{\normalfont\normalsize\color{GammaGreen}}

\usepackage{subfig}

\usepackage{caption}
\DeclareCaptionLabelFormat{abbrevfig}{\color{GammaRed}Fig.\ #2}
\DeclareCaptionLabelFormat{abbrevtab}{\color{GammaRed}Tab.\ #2}
\usepackage[pdftex]{hyperref}
\pdftrailerid{}
\hypersetup{colorlinks=true,linkcolor=GammaDarkGreen,citecolor=GammaDarkGreen,filecolor=GammaDarkGreen,urlcolor=GammaDarkGreen}

\addto\extrasenglish{%
}

\usepackage{geometry}
\usepackage[utf8]{inputenc}
\usepackage[T1]{fontenc}
\IfFileExists{nimbusmononarrow.sty}{\usepackage{nimbusmononarrow}}{}
\usepackage{tgheros}
\usepackage{sansmath}
\usepackage{fancyhdr}
\usepackage{titling}

\newcommand{\authorstyle}[1]{{\large\color{GammaCharcoal}#1}}
\newcommand{\institution}[1]{{\footnotesize\itshape\color{GammaDarkGreen}#1\/}}
\newcommand{\onbehalf}[1]{{\large\color{GammaCharcoal}#1}}

\pretitle{%
    \noindent
    \begin{minipage}[t]{0.63\textwidth}\vspace{20pt}
        \LARGE\color{GammaRed}
}

\posttitle{%
    \end{minipage}%
    \hfill
    \begin{minipage}[t]{0.33\textwidth}\vspace{-50pt}
        \raggedleft
        \includegraphics[width=\linewidth]{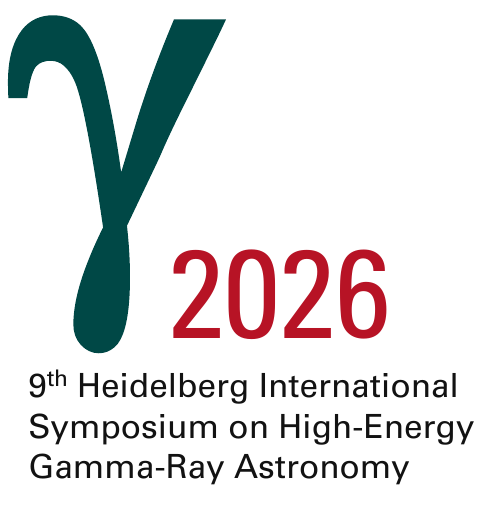}
    \end{minipage}%
}

\preauthor{\color{GammaDarkGreen}}
\postauthor{}
\predate{\begin{flushleft}\large\color{GammaRed}}
\postdate{\par\end{flushleft}}

\usepackage{lettrine}
\usepackage{xstring}
\newcommand{\initial}[1]{\lettrine[lines=2,findent=4pt,nindent=0pt]{\color{GammaRed}\emph{#1}}{}}
\newcommand{\lettrineabstract}[1]{\StrLeft{#1}{1}[\firstletter]\initial{\firstletter}\emph{{\StrGobbleLeft{#1}{1}}}}

\usepackage[backend=bibtex,style=numeric-comp,sorting=none,giveninits=true,citestyle=numeric]{biblatex}
\usepackage[autostyle=true]{csquotes}

\title{
    Preliminary VERITAS Investigation of Energy-Dependent Morphology in the CTA~1 Pulsar Wind Nebula
}

\author{
	\authorstyle{S.~Tandon\textcolor{GammaDarkGreen}{\textsuperscript{1}} \onbehalf{for the VERITAS Collaboration}}
	\newline\newline
    {\footnotesize
        \textsuperscript{\color{GammaDarkGreen}1}\institution{Physics Department, Columbia University, New York, NY 10027, USA}
    }\\
}

\date{30th December 2026}
\newcommand{\website}{\href{https://plan.events.mpg.de/event/543/}{Proceedings of the 9th Heidelberg Gamma-Ray Symposium}} 

\begin{document}
\sansmath\maketitle
\thispagestyle{fancy}

\lettrineabstract{In composite supernova remnant (SNR) systems, particle transport and escape are largely shaped by interactions between the pulsar wind nebula (PWN), the SNR shell, and the surrounding interstellar medium. CTA~1 is a $\sim$14 kyr old composite SNR that is expanding into an inhomogeneous ambient medium and may be approaching PWN-SNR interaction, making it an ideal source for examining this process. It consists of a radio SNR shell and a central PWN detected across a broad energy range from X-rays to TeV gamma rays, with recent LHAASO measurements of emission above 100 TeV. Since the initial VERITAS detection of the TeV PWN in 2013, VERITAS has roughly tripled its exposure on CTA~1. Using this updated $\sim$120-hr dataset, we present preliminary morphological and spectral analyses of this source from 0.8 to 10~TeV, finding a hard spectrum that connects smoothly with Fermi-LAT and LHAASO measurements. Energy-resolved skymaps suggest that the emission becomes more compact with increasing energy, with the lowest-energy emission extending toward a gap in the radio shell. These results are discussed in the context of PWN-SNR interaction influencing particle transport in evolved PWNe and the formation of TeV halos.}

\section{Introduction}
\begin{figure}[h]
    \centering
    \includegraphics[width=8.3cm]{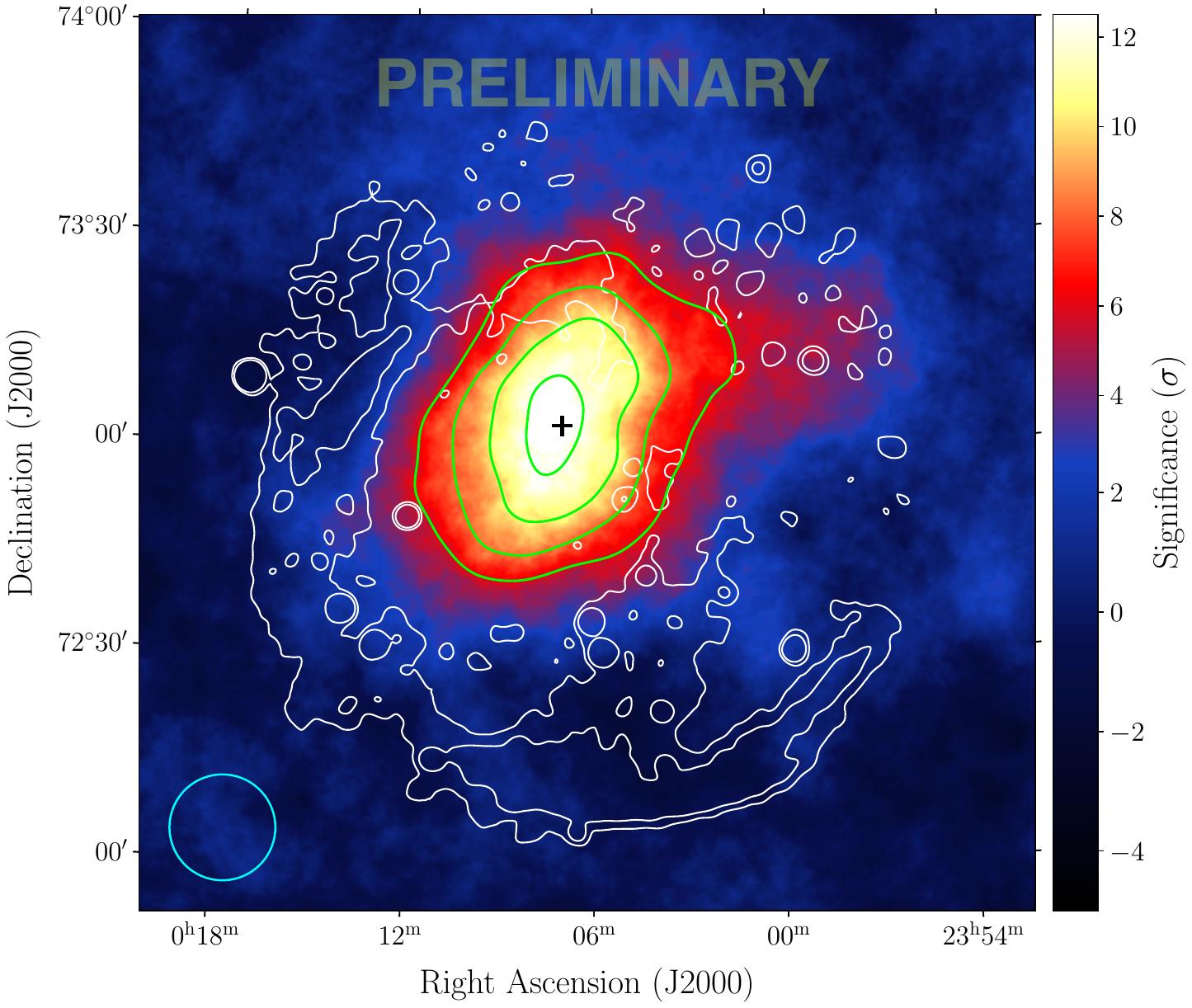}
\caption{VERITAS significance map of the CTA~1 region, generated using a 0.25$^\circ$ correlation radius. Smoothed significance contours representing 12, 10, 8, and 6$\sigma$ are overlaid in green. The position of PSR~J0007+7303 is marked by a black cross, and the radio SNR shell from \cite{pineault_breakout_1997} is overlaid in white. The blue circle in the bottom left illustrates the VERITAS PSF at 0.8~TeV (Section~\ref{sec:obs}).}
    \label{fig:skymap}
\end{figure}

CTA~1 is a high-Galactic-latitude ($b\approx+10^\circ$) composite SNR comprising a radio-bright shell, a gamma-ray pulsar, and a central leptonic PWN. Its radio shell is asymmetric, with a large gap or ``breakout'' in the northwest (Figure~\ref{fig:skymap}) interpreted as the expansion of the SNR shock into a low-density region~\cite{pineault_breakout_1997}. The PWN was first identified in X-rays with ROSAT and ASCA~\cite{slane_1997}, discovered at TeV energies by VERITAS in 2013~\cite{aliu_2013}, and recently also detected by LHAASO above 100~TeV~\cite{lhaaso_2025}. It is powered by the pulsar PSR~J0007+7303, whose pulsations were first detected in 0.1--5~GeV gamma rays by Fermi-LAT~\cite{abdo_2008} and later in X-rays with XMM-Newton~\cite{caraveo_2010, lin_pulsation_2010}. Chandra observations resolve a compact nebula around PSR~J0007+7303, revealing a torus, a bent jet, and a counter jet~\cite{halpern_2004, cxo_2026}.

As a composite SNR ages, the manner in which the PWN interacts with the surrounding ejecta and ambient environment determines how its particles are transported~\cite{gaensler_review_2006, olmi_2023}. The resulting PWN morphologies are quite diverse, each shaped by the pulsar's proper motion, density gradients in the interstellar medium (ISM), and, in middle-aged systems ($\sim$10--100~kyr), interaction with the SNR reverse shock. These factors can cause particle escape or preferential displacement of the nebula, and at later times may lead to the formation of the diffuse ``TeV halos'' seen around older pulsars~\cite{giacinti_2020}. CTA~1 offers a rare opportunity to investigate the onset of this process, given its pulsar's characteristic age of 13.9~kyr~\cite{yu_2025} and expansion into an asymmetric environment.

The 2013 VERITAS discovery of the CTA~1 PWN was based on 41~hours of data~\cite{aliu_2013}. VERITAS observed the region again in 2023--2024, gathering roughly three times the initial exposure. Here we present a preliminary study of the TeV PWN's morphological and spectral characteristics using the full dataset.

\section{Observations and Analysis}
\label{sec:obs}
VERITAS is an array of four imaging atmospheric Cherenkov telescopes located at the Fred Lawrence Whipple Observatory in southern Arizona~\cite{weekes_2002}, with a 3.5$^\circ$ field of view. The array observed CTA~1 initially from September 2010 to December 2011, and again from September 2023 to December 2024, for a total quality-selected livetime on the source of 117.4~hours. Observations were taken at a mean zenith angle of $42.8^\circ$, at which the 68\% containment radius of the point-spread function (PSF) ranges from 0.127$^\circ$ at 0.8~TeV to 0.075$^\circ$ at 10~TeV.

Calibration, image cleaning, event reconstruction and gamma-hadron separation were performed with the VERITAS analysis pipeline Eventdisplay v490.7~\cite{maier_2017}. The selected gamma-like events were analyzed with Gammapy~v2.0~\cite{gammapy_2023}, using three-dimensional maximum likelihood fits. Events were binned into 0.02$^\circ$ pixels on the sky and five logarithmically-spaced energy bins from 0.8 to 10~TeV. Parameterized spatial and spectral source models were forward-folded with instrument response functions and jointly fit to the data. Source models were compared using the Akaike information criterion (AIC)~\cite{akaike_1974}. Background rates were estimated directly from the CTA~1 observations with a 0.5$^\circ$-radius region around the pulsar masked.

\section{Results}
\subsection{Overall Morphology}

Figure~\ref{fig:skymap} shows a VERITAS significance map of the region, with the radio shell from~\cite{pineault_breakout_1997} overlaid in white. The TeV emission appears extended well beyond the PSF, lies within the interior of the radio shell, and is elongated along the southeast--northwest axis.

\begin{table}
    \centering
    \small
    \begin{tabular}{|p{2.3cm}|p{2.15cm}|p{2.15cm}|}
        \hline
        \rowcolor{lightgray}
        {\textbf{Parameter}} & {\textbf{Disk}} & {\textbf{Gaussian}} \\
        \hline \hline
        Centroid RA & $1.66^\circ\pm0.20^\circ$ & $1.73^\circ\pm0.06^\circ$ \\
        \hline
        Centroid Dec & $73.06^\circ\pm0.04^\circ$ & $73.07^\circ\pm0.02^\circ$ \\
        \hline
        Semi-major axis & $0.43^\circ\pm0.05^\circ$ & $0.29^\circ\pm0.03^\circ$ \\
        \hline
        Semi-minor axis & $0.31^\circ\pm0.06^\circ$ & $0.19^\circ\pm0.03^\circ$ \\
        \hline
        Position angle & $22.0^\circ\pm22.3^\circ$ & $29.2^\circ\pm8.2^\circ$ \\
        \hline
        $\Delta$AIC & 0 & $-15.05$ \\
        \hline
    \end{tabular}
    \caption{Preliminary best-fit extension parameters for the elliptical-disk and elliptical-Gaussian models, fit to the full 0.8--10~TeV dataset, with $1\sigma$ uncertainties. The axes are the disk radii for the disk and the $1\sigma$ (39\% containment) ellipse for the Gaussian. The position angle is measured clockwise from north. $\Delta$AIC is computed relative to the disk model.}
    \label{tab:morph}
\end{table}

The 2013 VERITAS analysis described the source extent as an elliptical Gaussian with $1\sigma$ semi-axes of $0.30^\circ$ and $0.24^\circ$, centered $5'$ from the pulsar~\cite{aliu_2013}. In our deeper analysis, both elliptical disk and elliptical Gaussian models were tested on the data, jointly fit with an assumed power-law spectrum (Table~\ref{tab:morph}). An elliptical Gaussian with $1\sigma$ semi-axes of $0.29^\circ$ and $0.19^\circ$ is statistically favored ($\Delta\mathrm{AIC}=-15$) and is adopted as the preferred morphological model for the rest of the analysis. The major axis is oriented $29^\circ\pm8^\circ$ clockwise from north, in the general direction of the radio shell breakout. The best-fit centroid lies only $1.2'$ from the position of PSR~J0007+7303.

\subsection{Energy-Dependent Morphology}
\begin{figure*}
    \centering
    \includegraphics[width=\textwidth]{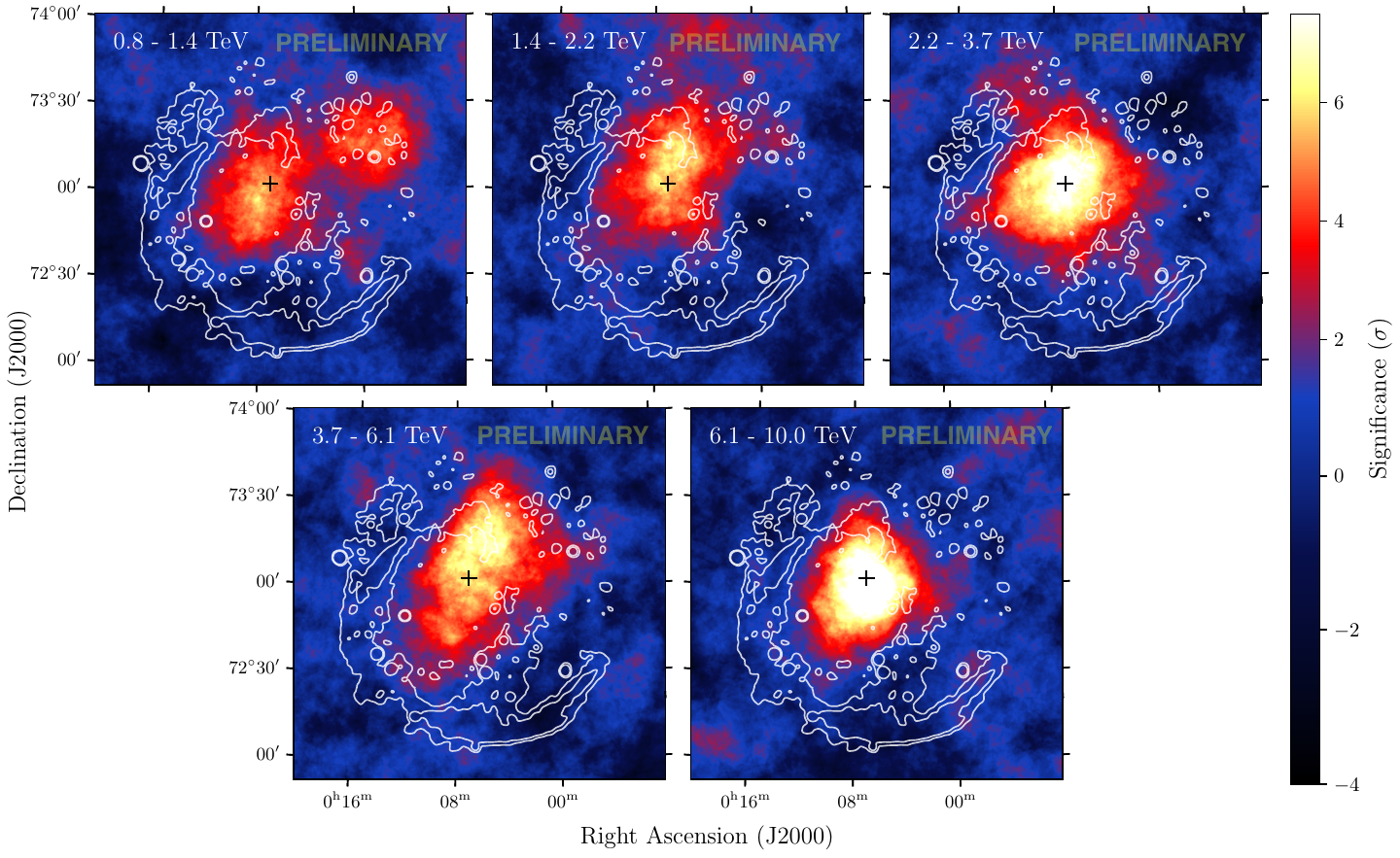}
    \caption{VERITAS significance maps of the CTA~1 PWN in five different energy ranges, generated using a 0.25$^\circ$ correlation radius. In the 0.8--1.4~TeV bin, the emission extends toward the radio shell breakout in the northwest. The location of PSR~J0007+7303 is marked with a black cross, and the radio SNR shell from \cite{pineault_breakout_1997} is overlaid in white. All plots share the same color scale.}
    \label{fig:energydependence}
\end{figure*}

Figure~\ref{fig:energydependence} shows VERITAS significance maps split up into the five energy bins of the analysis: $0.8$--$1.4$, $1.4$--$2.2$, $2.2$--$3.7$, $3.7$--$6.1$ and $6.1$--$10.0~\mathrm{TeV}$. The emission appears largest in the lowest band (0.8--1.4~TeV), with a component extending toward the northwest breakout of the radio shell. At higher energies, the emission appears more compact and more centered on the pulsar.

This possible energy-dependent behavior is supported by observations in neighboring gamma-ray bands. An early off-pulse analysis of Fermi-LAT data above 100~MeV found extended emission at the $\sim$2$\sigma$ level, with a symmetric disk of radius $\sim$0.6$^\circ$~\cite{abdo_2012}. More recent analyses above 50~GeV, where emission from PSR~J0007+7303 no longer dominates, find disk radii of $0.41^\circ\pm0.03^\circ$~\cite{zhou_2024} and $0.32^\circ\pm0.08^\circ$~\cite{cxo_2026}.

At higher energies, LHAASO measures a $1\sigma$ Gaussian extent of $0.23^\circ$ over 8--100~TeV and $0.17^\circ$ above 100~TeV~\cite{lhaaso_2025}. Combining these with earlier Fermi-LAT and VERITAS measurements, the LHAASO Collaboration reported energy-dependent morphology at the 2.5$\sigma$ level. The VERITAS maps presented here suggest the same behavior within a single instrument.

\subsection{Gamma-ray Spectrum}
\begin{figure}[h]
    \centering
    \includegraphics[width=8.3cm]{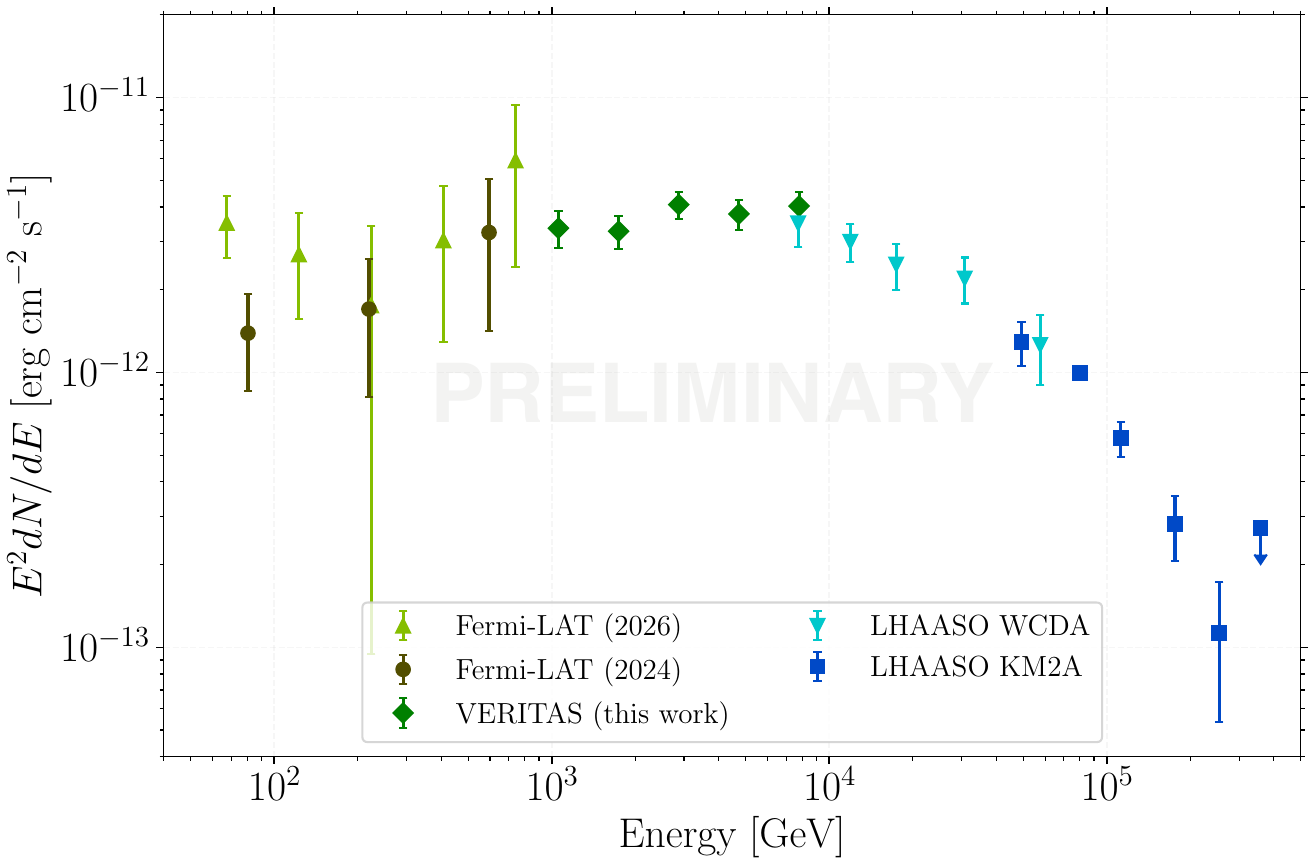}
    \caption{Preliminary gamma-ray spectrum of the CTA~1 PWN including VERITAS flux points from this work. Fermi-LAT points from~\cite{zhou_2024} and~\cite{cxo_2026}, and LHAASO WCDA and KM2A points from~\cite{lhaaso_2025} are included. Uncertainties on the VERITAS points are statistical only.}
    \label{fig:sed}
\end{figure}

A power-law fit jointly with the best-fit elliptical Gaussian morphology over 0.8--10~TeV gives a photon index $\Gamma = 1.90 \pm 0.05$ and a normalization of $(5.56\pm0.38)\times10^{-13}~\mathrm{TeV^{-1}\,s^{-1}\,cm^{-2}}$ at 2~TeV. Figure~\ref{fig:sed} shows the best-fit flux points next to adjacent Fermi-LAT and LHAASO measurements. Uncertainties are statistical only.

The VERITAS points appear to connect smoothly with the neighboring spectra. Compared with the 2013 result ($\Gamma = 2.2\pm0.2$~\cite{aliu_2013}), the spectrum is harder and the flux at 3~TeV is higher by a factor of about 2.8. We attribute this increase to the fitted spatial model capturing more of the extended emission than the 2013 analysis, which used a fixed circular integration region. Across the full energy range, the emission is hard at GeV energies and softens above $\sim$10~TeV, placing the peak of the PWN's inverse-Compton emission near the VERITAS band.

\section{Summary and Conclusions}
With roughly three times the exposure of the 2013 discovery, VERITAS resolves extended TeV emission from the CTA~1 PWN centered close to PSR~J0007+7303, with a hard spectrum of photon index $\Gamma = 1.90 \pm 0.05$. Energy-dependent skymaps suggest that the emission is largest at low energies, where it extends toward a breakout in the radio shell, and more compact at higher energies.

The observed morphology could be a superposition of two effects. First, high-energy particles cool rapidly and remain close to the pulsar, while lower-energy particles cool slowly enough to travel farther, as observed in several other PWNe~\cite{principe_2020, acharyya_2024, guo_2024}. Second, the asymmetric environment around CTA~1 may have brought the reverse shock back first from the southeast, displacing the oldest, low-energy particles toward the northwest gap \cite{temim_2015}. The bent pulsar jet observed by Chandra may be a sign of such an oncoming flow~\cite{cxo_2026}.

If the reverse shock has not yet reached the PWN, the northwest extension could instead trace the oldest, lowest-energy particles escaping toward the lower-density cavity. In either case, CTA~1 may be at an early stage of the process by which particles escape a PWN into the surrounding SNR, and eventually into the ISM, providing insight into the formation of TeV halos.

A quantitative investigation into the energy-dependent morphology, together with broadband spectral modeling and a reanalysis of archival XMM-Newton data, will be presented in a forthcoming VERITAS publication.

\section{Acknowledgements}
This research is supported by grants from the U.S. Department of Energy Office of Science, the U.S. National Science Foundation and the Smithsonian Institution, by NSERC in Canada, and by the Helmholtz Association in Germany. This research used resources provided by the Open Science Grid, which is supported by the National Science Foundation and the U.S. Department of Energy's Office of Science, and resources of the National Energy Research Scientific Computing Center (NERSC), a U.S. Department of Energy Office of Science User Facility operated under Contract No. DE-AC02-05CH11231. We acknowledge the excellent work of the technical support staff at the Smithsonian Astrophysical Observatory’s Fred Lawrence Whipple Observatory and at the collaborating institutions in the construction and operation of VERITAS.

\printbibliography[title={References}]

\end{document}